\documentclass[conference,10pt]{IEEEtran}
\newif\ifanon
\anonfalse
\usepackage[T1]{fontenc}
\usepackage{amsmath,amssymb}
\usepackage{graphicx}
\usepackage{booktabs}
\usepackage{multirow}
\usepackage{xcolor}
\usepackage{tikz}
\usetikzlibrary{arrows.meta,positioning,calc,shapes.geometric,fit,backgrounds,matrix}
\usepackage[noend]{algpseudocode}
\usepackage{algorithm}
\usepackage[hidelinks]{hyperref}
\usepackage{cite}

\newtheorem{theorem}{Theorem}
\newtheorem{lemma}{Lemma}

\definecolor{meas}{HTML}{1F5FA8}
\definecolor{hid}{HTML}{8A8F96}
\definecolor{cyc}{HTML}{C0392B}
\definecolor{boxfill}{HTML}{EEF3F9}

\tikzset{
  blk/.style={circle,draw,thick,minimum size=6.5mm,inner sep=0pt,font=\small},
  term/.style={circle,draw,dashed,minimum size=6.5mm,inner sep=0pt,font=\small},
  arc/.style={-{Stealth[length=2.2mm]},hid,thick},
  marc/.style={-{Stealth[length=2.4mm]},meas,line width=1.6pt},
  stp/.style={draw,rounded corners=2pt,fill=boxfill,align=center,font=\footnotesize,inner sep=3pt},
  flow/.style={-{Stealth[length=2mm]},thick}
}

\newcommand{\bG}{\beta_G}
\newcommand{\bB}{\beta_B}

\begin{document}

\title{Fewest Edge Counters for Exact Block Profiles:\\ Settling the 1994 Conjecture of Ball and Larus}

\ifanon
\author{\IEEEauthorblockN{Anonymous Author(s)}
\IEEEauthorblockA{Affiliation withheld for double-blind review}}
\else
\author{\IEEEauthorblockN{S M Abdulla Al Mamun\textsuperscript{1},
Mohd. Ruhul Ameen\textsuperscript{1},
Akif Islam\textsuperscript{2}}
\IEEEauthorblockA{\textsuperscript{1}Department of Computer Science, The University of Manchester, UK\\
\textsuperscript{2}Department of Computer Science and Engineering, University of Rajshahi, Bangladesh\\
abdulla5akash@gmail.com, mohdruhul.ameen@postgrad.manchester.ac.uk, iamakifislam@gmail.com}}
\fi

\maketitle

\begin{abstract}
A profiler often needs only one number per basic block: how many times it ran.
It can get these numbers by counting control transfers on a few edges and solving for the rest.
Fewer counters mean less instrumentation, so which edges should it count?
In 1994 Ball and Larus asked this question, gave a heuristic, and conjectured that finding the fewest counters is NP-complete.
The question has stayed open since then.
We prove their conjecture.
Choosing the fewest edge counters, or the cheapest ones, is NP-complete and APX-hard, even on simple acyclic control-flow graphs in which every block has at most two predecessors and two successors.
The result holds whether or not the profiler knows the number of calls, and for a single execution as well as for many.
The key is to view what unmeasured edges can hide as cycles in a graph of block ports, and to study how these cycles interact through shared blocks.
The same view gives an exact algorithm whose cost grows only with a small structural parameter, and a simple priority rule that never makes a spanning-tree plan worse.
The main hardness results are machine-checked in Coq and Lean.
On 2,751 compiler graphs from ten open-source C projects, the rule left only 14 counters above the optimum.
In executable builds, however, almost all of an apparent saving in counter updates came from choosing a different spanning tree, not from counting fewer edges.
\end{abstract}


% =================================================================
\section{Introduction}
% =================================================================

Many tools need to know how often each basic block of a program runs.
Profile-guided optimizers use these counts~\cite{he22,ayupov24}, and so do testing and coverage tools~\cite{ball94,chen22}.
Profiles are also collected from deployed software, where every extra counter costs users time~\cite{elbaum05}.
A compiler collects them by inserting counters, and each counter costs an update at run time.
So a profiler should insert as few counters as it can, while still recovering every block count exactly.

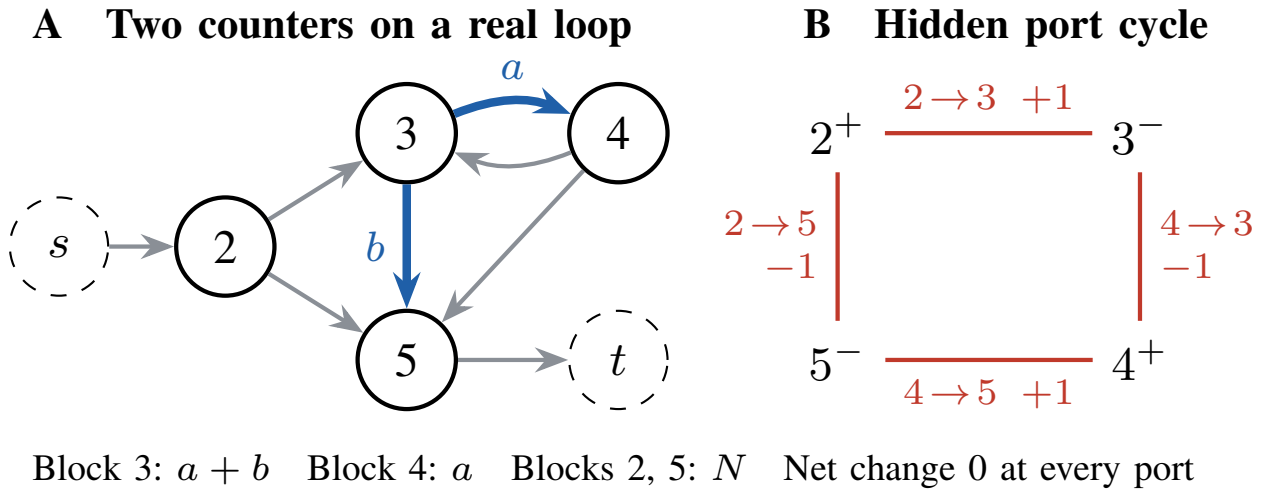
\begin{figure}[t]
\centering
\begin{tikzpicture}[node distance=9mm]
\node[font=\footnotesize\bfseries,anchor=west] at (-0.3,1.45) {A\quad Two counters on a real loop};
\node[term] (s) at (0,0) {$s$};
\node[blk] (b2) at (1.1,0) {2};
\node[blk] (b3) at (2.3,0.75) {3};
\node[blk] (b4) at (3.7,0.75) {4};
\node[blk] (b5) at (2.3,-0.75) {5};
\node[term] (t) at (3.7,-0.75) {$t$};
\draw[arc] (s)--(b2);
\draw[arc] (b2)--(b3);
\draw[arc] (b2)--(b5);
\draw[marc] (b3) to[bend left=22] node[above,font=\footnotesize,text=meas]{$a$} (b4);
\draw[arc] (b4) to[bend left=22] (b3);
\draw[marc] (b3) to node[left,font=\footnotesize,text=meas]{$b$} (b5);
\draw[arc] (b4)--(b5);
\draw[arc] (b5)--(t);
\node[font=\scriptsize,align=left,anchor=north west] at (-0.3,-1.25)
 {Block 3: $a+b$\quad Block 4: $a$\quad Blocks 2, 5: $N$};
% panel B
\begin{scope}[xshift=5.15cm]
\node[font=\footnotesize\bfseries,anchor=west] at (-0.35,1.45) {B\quad Hidden port cycle};
\node[font=\small] (p2) at (0,0.75) {$2^{+}$};
\node[font=\small] (p3) at (2.0,0.75) {$3^{-}$};
\node[font=\small] (p4) at (2.0,-0.75) {$4^{+}$};
\node[font=\small] (p5) at (0,-0.75) {$5^{-}$};
\draw[cyc,thick] (p2)--node[above,font=\scriptsize]{$2\!\to\!3$\; $+1$}(p3);
\draw[cyc,thick] (p3)--node[right,font=\scriptsize,align=left]{$4\!\to\!3$\\$-1$}(p4);
\draw[cyc,thick] (p4)--node[below,font=\scriptsize]{$4\!\to\!5$\; $+1$}(p5);
\draw[cyc,thick] (p5)--node[left,font=\scriptsize,align=right]{$2\!\to\!5$\\$-1$}(p2);
\node[font=\scriptsize,align=center,anchor=north] at (1.0,-1.25) {Net change 0 at every port};
\end{scope}
\end{tikzpicture}
\caption{The problem on a compiled loop (\texttt{WebPRescalerExport}, libwebp 1.4.0, GCC 15.2 \texttt{-O2}).
(A)~Counting the two thick edges and the number of calls $N$ fixes every block count.
A spanning-tree plan for all edge counts needs three counters.
(B)~$v^{+}$ is where block $v$ is left and $v^{-}$ where it is entered. The four unmeasured edges form a cycle on these ports.
Changing their counts by the signs shown leaves every block count unchanged.}
\label{fig:intro}
\end{figure}

Consider a real loop: \texttt{WebPRescalerExport} from libwebp~1.4.0, compiled with GCC~15.2 at \texttt{-O2} (\figurename~\ref{fig:intro}A).
Its graph has four blocks, numbered 2 to 5, plus an entry $s$ and an exit $t$.
We want to know how often each block runs.
The test harness already counts the calls; call this number $N$.
Now count two edges: $3\to4$, giving $a$, and $3\to5$, giving $b$.
Block~3 runs $a+b$ times and block~4 runs $a$ times.
Blocks~2 and~5 each run $N$ times.
Two counters give the whole block profile.

The usual method needs more.
It measures enough edges to recover every \emph{edge} count, using the edges outside a spanning tree~\cite{knuth73,ball94}.
Here the graph has eight edges and six vertices, so this method uses three counters.
The two-counter plan saves one because it leaves some edge counts unknown, yet every block count is still fixed.
\figurename~\ref{fig:intro}B shows why.
The four unmeasured edges $2\to3$, $4\to3$, $4\to5$ and $2\to5$ form a cycle.
Adding one to two of these edges and subtracting one from the other two changes no block count.
For example, one call along $2,3,4,3,4,5$ and one call along $2,5$ give $a=2$ and $b=0$.
Two calls along $2,3,4,5$ give the same readings.
The edge $2\to3$ runs once in the first case and twice in the second, but every block count is the same.

This raises a clear question.
\emph{Which edges should a profiler count to recover all block counts with the fewest counters?}
Ball and Larus asked this question in their 1994 journal paper~\cite{ball94}, which extends their 1992 conference paper~\cite{ball92}.
They described when unmeasured cycles keep block counts intact, gave a tree heuristic, and conjectured that the minimization problem is NP-complete.
In 2022, Chen et al.\ still listed it as open~\cite{chen22}.

We settle it.
The answer depends on exactly what the profiler observes, so we fix this first.
The profiler may or may not know the number of calls, and it may see one execution or the sum of many.
We prove that the problem is NP-complete in each of these settings.
It stays hard on simple acyclic graphs in which every block has at most two predecessors and two successors.
The difficulty comes from a simple source.
Each hidden cycle like the one in \figurename~\ref{fig:intro}B can save one counter.
But two such cycles can share a block, and two shared blocks can let counts flow between the cycles and change a block total.
Choosing which cycles to hide is then a feedback vertex set problem.

The same view also helps in practice.
It gives an exact algorithm that is fast when the graph has few port cycles, and a priority rule that improves the classical tree plan without ever making it worse.
We test both on GCC graphs and in executable builds.

This paper makes three contributions.
We prove the Ball--Larus conjecture and show exactly which settings keep the problem hard.
We give an exact algorithm and a safe priority rule, both checked against machine-verified certificates.
And we show that in real builds, a smaller plan does not by itself mean fewer counter updates, because most of the observed saving came from a different choice of tree.
Profiler designers can use these results to decide when looking for a smaller plan is worth the effort.

% =================================================================
\section{A Question Open Since 1994}
% =================================================================

\begin{figure}[t]
\centering
\begin{tikzpicture}[
  ev/.style={font=\scriptsize,align=left,anchor=west,text width=6.2cm},
  yr/.style={font=\scriptsize\bfseries,anchor=east}]
\draw[thick,hid] (0,0.15) -- (0,-4.25);
\foreach \y/\yr/\c/\txt in {
 0/1973/meas/{Knuth and Stevenson: fewest counting points for exact \emph{block} counts, with counters placed on blocks~\cite{knuth73}.},
 -0.85/1982/meas/{Probert: optimal probe insertion for well-delimited programs~\cite{probert82}.},
 -1.7/1994/meas/{Ball and Larus: counters on \emph{edges}; tree heuristic; conjecture that the fewest edge counters for block counts is NP-complete~\cite{ball94}.},
 -2.55/2022/meas/{Chen et al.: minimum coverage instrumentation; the counting problem is still listed as open~\cite{chen22}.},
 -3.6/This paper/cyc/{The conjecture holds: NP-complete and APX-hard on simple binary DAGs; exact FPT algorithm; machine-checked proofs.}}
{
 \fill[\c] (0,\y) circle (2.2pt);
 \node[yr] at (-0.15,\y) {\yr};
 \node[ev] at (0.2,\y) {\txt};
}
\end{tikzpicture}
\caption{The question this paper answers. Earlier work either placed counters on blocks, where the problem is solved~\cite{knuth73}, or recorded only whether a block ran~\cite{chen22}.}
\label{fig:timeline}
\end{figure}
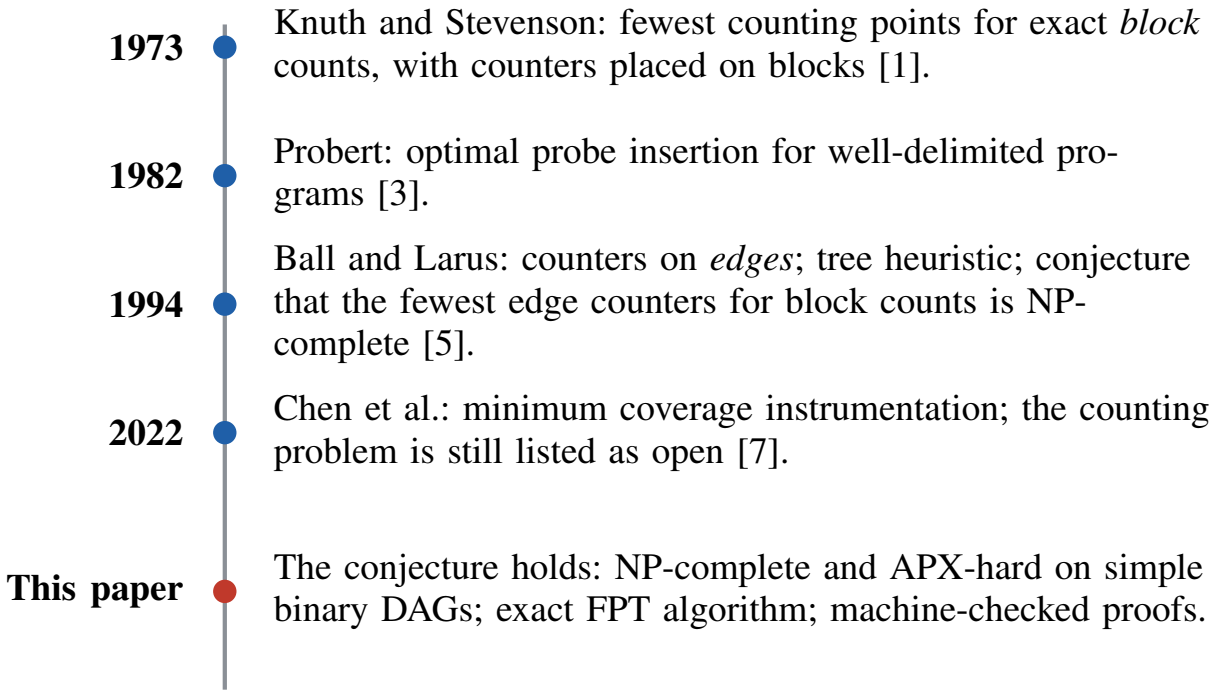

\figurename~\ref{fig:timeline} places the question in its history.

\textbf{Counting blocks with counters on blocks.}
Knuth and Stevenson showed how to choose the fewest block counters when the counters sit on blocks~\cite{knuth73}.
Nahapetian gave the matching view as flows on nodes~\cite{nahapetian73}.
This version is solved: leave a spanning forest of ``switches'' unmeasured and count the rest.

\textbf{Counting blocks with counters on edges.}
Ball and Larus studied the case where counters sit on control transfers (edges) instead of inside blocks~\cite{ball94}.
They separated \emph{where} a counter sits from \emph{what} the profile must recover.
For edge profiles a spanning tree is optimal.
For block profiles they showed that an unmeasured cycle is safe exactly when it alternates: at each vertex both cycle edges enter, or both leave~\cite[Secs.~3.3--3.4]{ball94}.
They gave a marked tree heuristic and conjectured that the minimum is NP-complete.

\textbf{Recording only whether a block ran.}
Later work turned to coverage, where a block needs one bit, not a count.
Dominator-based methods~\cite{agrawal94}, probe removal after a hit~\cite{tikir02}, customized coverage~\cite{ohmann16,michini24} and minimum coverage instrumentation~\cite{chen22} all use this weaker observation.
A bit forgets how often a block ran, so these results do not answer the counting question.
Chen et al.\ say so directly and list the counting problem as open~\cite{chen22}.

\textbf{Where knowledge stops.}
So the exact cost of block counting with edge counters was unknown for three decades.
No one had shown it hard, and no one had an exact algorithm with a useful bound.
It was also unclear whether the gap mattered in compiled code, and whether a smaller plan meant fewer counter updates.
The rest of this paper answers these questions in order.

% =================================================================
\section{What the Counters Determine}
% =================================================================

We first state precisely when a set of counters recovers all block counts.

\textbf{Model.}
A control-flow graph $G=(V,E)$ is a directed multigraph with $n$ vertices and $m$ edges.
The entry $s$ has no incoming edge, the exit $t$ has no outgoing edge, and every vertex lies on some $s$--$t$ walk.
A graph is \emph{binary} if every in-degree and out-degree is at most two.
An execution is an $s$--$t$ walk, and a \emph{batch} is a list of $N$ walks.
The visit count of a block is the number of times the batch enters it.
A \emph{plan} $P\subseteq E$ counts the edges in $P$ and hides $U=E\setminus P$.
A plan is \emph{valid} if equal readings always imply equal visit counts at every block.
We study three settings (\tablename~\ref{tab:settings}).
In the \emph{known-total} setting the profiler also sees $N$; this is our default.
In the \emph{unknown-total} setting it does not.
In the \emph{one-walk} setting $N=1$.
We minimize either the number of counters $|P|$ or their total price $\sum_{e\in P}w_e$.
A price can be the edge count of a training run.

We allow every $s$--$t$ walk in the graph.
Real branch conditions may rule some out, so our optimum is an upper bound on what a profiler that knows the program's semantics could achieve.

\begin{table}[t]
\centering
\caption{What the profiler observes in each setting.}
\label{tab:settings}
\small
\setlength{\tabcolsep}{3pt}
\begin{tabular}{@{}lll@{}}
\toprule
Setting & Readings & Typical use \\
\midrule
Known total (default) & counted edges $+$ $N$ & harness counts calls \\
Unknown total & counted edges only & no call counter \\
One walk & counted edges, $N=1$ & one traced run \\
\bottomrule
\end{tabular}
\end{table}

\textbf{The port graph.}
Split each block $v$ into a departure port $v^{+}$ and an arrival port $v^{-}$.
The \emph{port graph} $B$ has an undirected edge $u^{+}v^{-}$ for each edge $u\to v$~\cite{bangjensen17} (\figurename~\ref{fig:intro}B).
For an edge set $F$, let $\bG(F)$ be its undirected cycle rank in $G$ and $\bB(F)$ its cycle rank in $B$.
The cycle rank is the number of edges minus vertices plus connected components.
Since $B$ splits vertices, $\bB(F)\le\bG(F)$.
\tablename~\ref{tab:notation} lists the symbols used in the rest of the paper.

\begin{table}[t]
\centering
\caption{Notation.}
\label{tab:notation}
\small
\setlength{\tabcolsep}{4pt}
\begin{tabular}{@{}lp{6.3cm}@{}}
\toprule
Symbol & Meaning \\
\midrule
$P$, $U$ & counted edges (the plan) and hidden edges \\
$B$ & port graph: block $v$ split into $v^{+}$ (leave) and $v^{-}$ (enter) \\
$\bG(F)$, $\bB(F)$ & cycle rank of edge set $F$ in $G$ and in $B$ \\
$r=m-n+1$ & counters in a spanning-tree plan \\
$q=\bB(E)$ & independent port cycles; most a plan can save \\
$C$, $W$ & fewest counters; lowest total price \\
$D$, $\tau(D)$ & ring interaction graph; its minimum feedback vertex set \\
$H$, $A$ & critical edges; critical edges on port cycles \\
\bottomrule
\end{tabular}
\end{table}

\begin{lemma}[Recovery]\label{lem:recovery}
A known-total plan is valid if and only if
\begin{equation}\label{eq:rank}
\bG(U)=\bB(U).
\end{equation}
Equivalently, every simple cycle in $U$ alternates.
An unknown-total plan is valid if and only if \eqref{eq:rank} holds and $s$ and $t$ lie in different components of $U$.
\end{lemma}

\begin{IEEEproof}[Proof sketch]
Two batches of the same size with equal readings differ by an integer circulation on $U$.
A difference leaves all visits unchanged exactly when it balances separately at each arrival port and each departure port, that is, when it is a circulation on $B$.
The two spaces have dimensions $\bG(U)$ and $\bB(U)$.
For the converse, every integer circulation on $U$ is the difference of two real batches: add it to a batch that covers every edge many times, and cut Euler tours into walks.
For unknown totals, add an unobserved return edge $t\to s$.
\end{IEEEproof}

This recovers the cycle condition of Ball and Larus~\cite{ball94} and gives a linear-algebra test.
It also gives a lower bound.
Let $r=m-n+1$ be the number of counters in a spanning-tree plan, and let $q=\bB(E)$ be the number of independent port cycles.
Then every valid plan uses at least $r-q$ counters.
We call $r$ minus the optimum the \emph{saving over a tree}.

\textbf{One walk needs a different test.}
Rank equality is too strict for a single execution.
On vertices $s,x,b,y,t$, count $s\to x$ and $y\to t$ and hide the rest.
The batches $(s\,b\,y\,t,\; s\,x\,t)$ and $(s\,t,\; s\,x\,y\,t)$ give the same readings but visit $b$ different numbers of times.
A single walk reveals which start and finish it used in the hidden part, so this ambiguity needs at least two calls.
For any fixed $N$, validity for exactly $N$ walks can be decided in $(n+m)^{O(N)}$ time by a search over strongly connected components.

\textbf{How many calls expose an error?}
A test of a profiler with only one call can miss a real error.

\begin{theorem}[First ambiguity]\label{thm:first}
For $n\ge3$, every known-total failure has a witness with at most $\lfloor (n-1)/2\rfloor$ calls per side and a difference of one visit at some block.
This bound is tight, even on simple DAGs.
\end{theorem}

\begin{IEEEproof}[Proof sketch]
Take a hidden simple cycle that does not alternate.
Split it into maximal forward runs and backward runs.
Both lists of runs start at the same vertices and end at the same vertices, so the same prefix and suffix turn them into two batches with equal readings.
At least one inner vertex is visited on only one side.
With $h$ runs per side there are $2h$ endpoints and at least one inner vertex, so $2h+1\le n$.
\end{IEEEproof}

\figurename~\ref{fig:ambiguity} shows the tight family for $h=3$.
Each call picks a row $L_i$ and a column $R_j$.
The counted edges and $N$ fix how many calls use each row and each column.
Moving one call from a diagonal to a shift in some row forces a move in the next row, and so on around all rows.
So no difference appears until every row has a call.
A decoder tested only with single calls can therefore look correct and still be wrong.

\begin{figure}[t]
\centering
\begin{tikzpicture}[x=1cm,y=1cm]
\node[font=\footnotesize\bfseries,anchor=west] at (-0.35,0.65) {A\quad Hidden routes ($h=3$)};
\node[blk] (L0) at (0,0) {$s$};
\node[blk] (L1) at (0,-0.95) {$L_1$};
\node[blk] (L2) at (0,-1.9) {$L_2$};
\node[blk] (R0) at (2.6,0) {$t$};
\node[blk] (R1) at (2.6,-0.95) {$R_1$};
\node[blk] (R2) at (2.6,-1.9) {$R_2$};
\node[blk,minimum size=5mm] (b) at (1.3,0) {$b$};
\draw[arc] (L0)--(b); \draw[arc] (b)--(R0);
\draw[arc] (L0)--(R1); \draw[arc] (L1)--(R1); \draw[arc] (L1)--(R2);
\draw[arc] (L2)--(R2); \draw[arc] (L2) to[out=20,in=235] (R0);
\draw[marc] (L0) to[bend right=40] (L1);
\draw[marc] (L0) to[bend right=55] (L2);
\draw[marc] (R1) to[bend right=40] (R0);
\draw[marc] (R2) to[bend right=55] (R0);
\begin{scope}[xshift=4.45cm]
\node[font=\footnotesize\bfseries,anchor=west] at (-0.6,0.65) {B\quad Diagonals minus shifts};
\matrix[matrix of nodes,nodes={font=\scriptsize,minimum width=6mm,minimum height=4mm,anchor=center},column sep=0pt,row sep=0pt] (M) at (0.75,-0.85) {
      & $t$ & $R_1$ & $R_2$ & $\Sigma$ \\
 $s$  & $+1$ & $-1$ & $0$ & $0$ \\
 $L_1$& $0$ & $+1$ & $-1$ & $0$ \\
 $L_2$& $-1$ & $0$ & $+1$ & $0$ \\
 $\Sigma$ & $0$ & $0$ & $0$ & \\};
\end{scope}
\end{tikzpicture}
\caption{The tight family of Theorem~\ref{thm:first}. Thick edges are counted. (B)~Two batches of three calls differ only by this table of row and column choices. Every margin is zero, so all readings agree, yet block $b$ is visited a different number of times.}
\label{fig:ambiguity}
\end{figure}

% =================================================================
\section{Why Choosing Counters Is Hard}
% =================================================================

We now show that the minimum is hard to find.
The idea is to look at how port cycles meet.

\subsection{Rings and their interactions}

\begin{figure}[t]
\centering
\begin{tikzpicture}[
  ring/.style={draw,thick,cyc,minimum size=9mm,rounded corners=1pt},
  own/.style={circle,draw,thick,fill=boxfill,minimum size=5mm,inner sep=0pt,font=\scriptsize}]
\node[font=\footnotesize\bfseries,anchor=west] at (-0.3,1.0) {A\quad One shared block};
\node[ring] (r1) at (0.3,0) {};
\node[ring] (r2) at (1.7,0) {};
\node[font=\scriptsize] at (1.0,0.55) {$v$};
\draw[meas,line width=1.2pt] (0.75,0)--(1.25,0);
\node[own] (o1) at (2.7,0.3) {1};
\node[own] (o2) at (2.7,-0.35) {2};
\draw[thick] (o1)--(o2);
\node[font=\scriptsize,align=center] at (1.3,-0.75) {$D$ is a forest: hide both};
\begin{scope}[xshift=4.3cm]
\node[font=\footnotesize\bfseries,anchor=west] at (-0.3,1.0) {B\quad Two shared blocks};
\node[ring] (r3) at (0.3,0) {};
\node[ring] (r4) at (1.7,0) {};
\node[font=\scriptsize] at (1.0,0.42) {$v$};
\node[font=\scriptsize] at (1.0,-0.38) {$w$};
\draw[meas,line width=1.2pt] (0.75,0.18)--(1.25,0.18);
\draw[meas,line width=1.2pt] (0.75,-0.18)--(1.25,-0.18);
\node[own] (o3) at (2.7,0.3) {1};
\node[own] (o4) at (2.7,-0.35) {2};
\draw[thick] (o3) to[bend left=30] (o4);
\draw[thick] (o3) to[bend right=30] (o4);
\node[font=\scriptsize,align=center] at (1.3,-0.75) {$D$ has a cycle: hide one};
\end{scope}
\end{tikzpicture}
\caption{Rings (port cycles, red) that share blocks. Each shared block is a link in the interaction graph $D$ (right of each panel). Hiding a set of rings is safe exactly when those rings induce a forest in $D$.}
\label{fig:rings}
\end{figure}
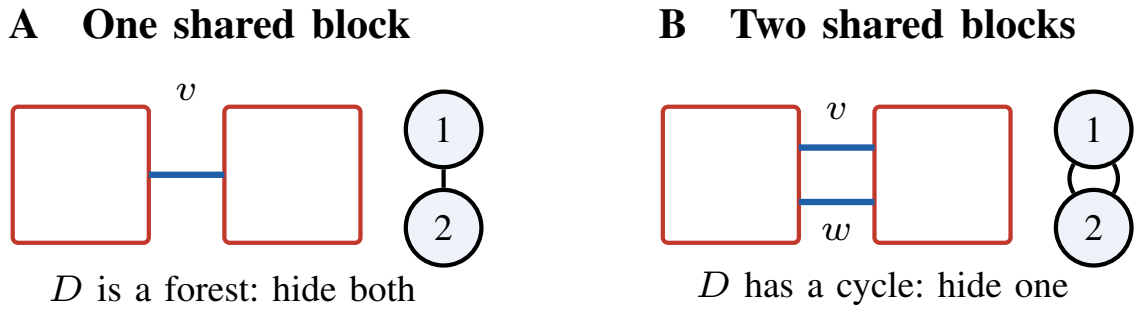

When $G$ is binary, every component of the port graph $B$ is a path or a cycle.
We call each cycle a \emph{ring}.
Hiding all edges of one ring saves one counter, as in \figurename~\ref{fig:intro}B.
Two rings can share a block $v$ when one ring uses $v^{+}$ and the other uses $v^{-}$.
Build an undirected multigraph $D$ with one vertex per ring and one link for each such shared block.
\figurename~\ref{fig:rings} shows the two cases.
One shared block is harmless: both rings can be hidden.
A second shared block closes a cycle in $D$, and counts can then move between the two rings and change a block total.

Let $\tau(D)$ be the size of a minimum feedback vertex set of $D$: the fewest rings to delete so that the rest is a forest.
Loops and parallel links count as cycles.
Let $C$ be the fewest known-total counters.

\begin{theorem}[Exact savings]\label{thm:exact}
In a binary graph with a known total,
\[
C = r - q + \tau(D).
\]
The intact rings of any valid hidden set induce a forest in $D$, and every induced forest can be realized.
\end{theorem}

\begin{IEEEproof}[Proof sketch]
Hide the edges of a set $X$ of rings.
In $B$ these edges have rank $|X|$.
In $G$, each shared block joins two rings, so $\bG = |X| + \beta(D[X])$.
By Lemma~\ref{lem:recovery} the set is valid exactly when $D[X]$ is a forest.
Extending a valid set across components never breaks validity, so the best saving is $q-\tau(D)$.
\end{IEEEproof}

So the saving over a tree is the size of a largest induced forest in $D$.
Finding the best plan is finding the smallest feedback vertex set of the ring graph.

\subsection{The reduction}

\begin{figure}[t]
\centering
\begin{tikzpicture}[node distance=3.5mm]
\node[stp] (h) {Loop-free multigraph $H$\\(feedback vertex set instance)};
\node[stp,below=of h] (r) {One ring per vertex $i$\\($k_i$ departure and $k_i$ arrival slots)};
\node[stp,below=of r] (l) {One shared block per link $i\to i'$\\(arrival slot of $i$ = departure slot of $i'$)};
\node[stp,below=of l] (w) {Feeder chain from $s$ and drain chain to $t$\\feed the unused private slots};
\node[stp,below=of w,fill=white,draw=cyc,thick] (g) {Simple binary DAG $G$ with $D=H$:\quad $C = r - h + \tau(H)$};
\foreach \a/\b in {h/r,r/l,l/w,w/g} \draw[flow] (\a)--(\b);
\end{tikzpicture}
\caption{Building a control-flow graph whose ring graph is any given multigraph $H$ with $h$ vertices. Rings follow increasing vertex labels, so the result is acyclic. The chains also carry a physical price profile.}
\label{fig:reduction}
\end{figure}
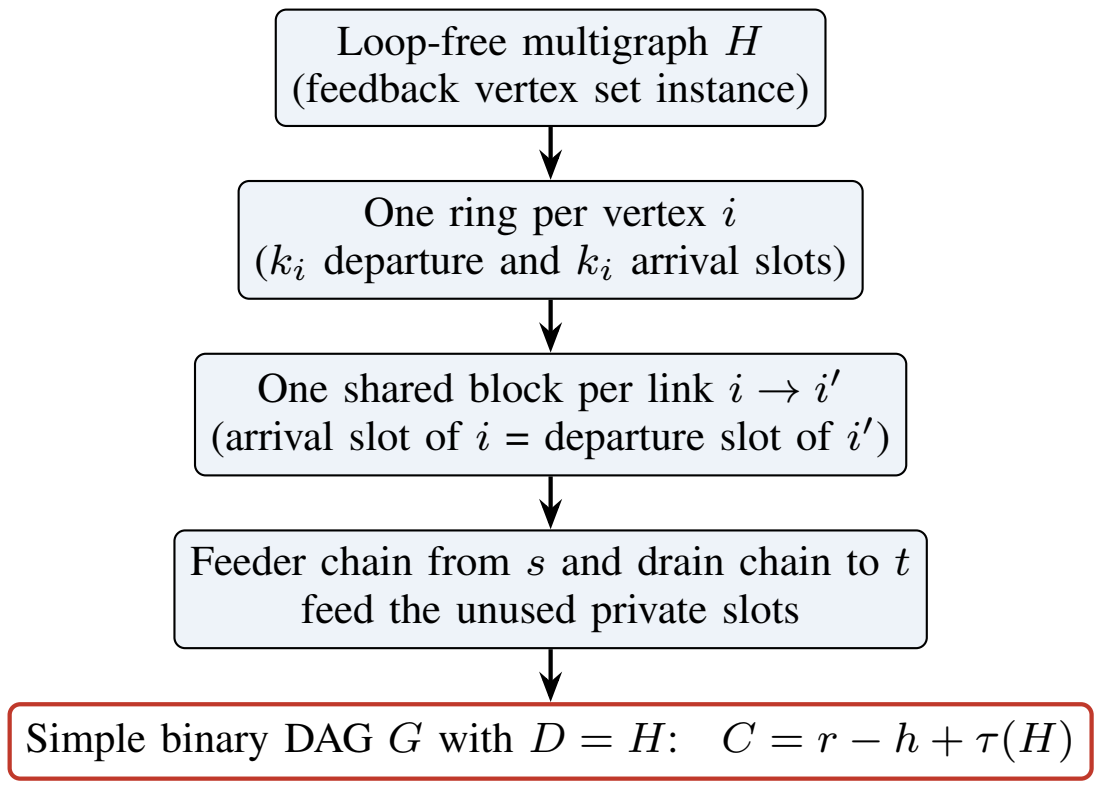

Feedback vertex set is NP-hard, but Theorem~\ref{thm:exact} only goes one way.
We need every multigraph to appear as some $D$ of a real control-flow graph.
\figurename~\ref{fig:reduction} shows the construction.

\begin{theorem}[Placement complexity]\label{thm:np}
For either the number of counters or their total price, deciding whether a valid plan exists within a given budget is NP-complete, and minimization is APX-hard.
Both hold on simple binary DAGs for batches with known or unknown total, and on simple binary graphs with one outer repeat loop for a single walk.
The prices may be strictly positive integers given by one real execution profile.
\end{theorem}

\begin{IEEEproof}[Proof sketch]
Membership in NP follows from Lemma~\ref{lem:recovery}, or from the $N$-walk test for one walk.
For hardness, build $G$ from $H$ as in \figurename~\ref{fig:reduction}.
Each vertex $i$ of $H$ becomes a ring with $k_i\ge2$ slots per side.
Each link becomes a block shared by two rings.
Unused slots are fed from $s$ by a binary chain and drained to $t$ by a reversed chain.
Then $D=H$, $q=h$, and Theorem~\ref{thm:exact} gives $C=r-h+\tau(H)$.
For prices, give the two chains the counts of $2p+1$ real walks and all other edges price one; the optimum price equals $C$.
For unknown totals the return edge joins the two chains and adds exactly one.
For one walk, a header that repeats the body turns one walk into any batch.
For APX-hardness, start from vertex cover on graphs of maximum degree three~\cite{alimonti00} and double every edge; induced forests become independent sets, and the reduction keeps additive error.
\end{IEEEproof}

For counter sites alone, the repeat loop is not needed.

\begin{theorem}\label{thm:onewalk}
For one walk on simple binary DAGs, minimizing the number of counters is APX-hard and its budget version is NP-complete.
\end{theorem}

\begin{IEEEproof}[Proof sketch]
In a simple DAG, a plan is valid for one walk exactly when the hidden graph has at most one directed path between any ordered pair of vertices.
Two such paths can share a prefix and suffix, and the topological order fixes the order of visits.
We adapt a network of Dietzfelbinger and Jaberi~\cite{dietzfelbinger15}.
Each edge of a subcubic vertex cover instance gets an inlet and an outlet.
Each vertex merges its inlets by a binary tree, passes them through one central edge, and splits them to its outlets.
Two different paths can only join an inlet to its own outlet through the two ends of that edge, so counting the central edges of a cover suffices, and every plan yields a cover.
Two chains of triangles give unique terminals and add exactly $2l+1$ counters.
\end{IEEEproof}

\tablename~\ref{tab:complexity} collects the results.
All three settings are hard, even on simple acyclic graphs with binary branches and joins.

\begin{table}[t]
\centering
\caption{Complexity of choosing edge counters for exact block counts. All hardness results hold on simple graphs with in- and out-degree at most two.}
\label{tab:complexity}
\small
\setlength{\tabcolsep}{4pt}
\begin{tabular}{@{}llll@{}}
\toprule
Setting & Graph & Objective & Result \\
\midrule
Known total & DAG & sites, price & NP-c., APX-hard \\
Unknown total & DAG & sites, price & NP-c., APX-hard \\
One walk & DAG & sites & NP-c., APX-hard \\
One walk & one repeat loop & sites, price & NP-c., APX-hard \\
\midrule
Known total & binary & sites & $C=r-q+\tau(D)$ \\
Known total & any & sites, price & $2^{3q}(n{+}m)^{O(1)}$ \\
Fixed $N$ walks & any & validity test & $(n{+}m)^{O(N)}$ \\
\bottomrule
\end{tabular}
\end{table}

% =================================================================
\section{Constructing Good Plans}
% =================================================================

Hardness does not mean that real graphs are hard.
Compiled functions have few port cycles, so we look for methods whose cost depends on $q$.

\subsection{An exact search}

\begin{theorem}\label{thm:fpt}
For known totals and nonnegative prices, an optimal plan can be found in $2^{3q}(n+m)^{O(1)}$ time.
\end{theorem}

\begin{IEEEproof}[Proof sketch]
In the cyclic part of $B$, contract maximal chains of degree-two ports.
A component of rank $j>1$ has at most $3j-3$ chains, so there are at most $3q$ chains.
Any port cycle that uses one edge of a chain uses the whole chain.
So the cyclic part of an optimal hidden set is a union of chains.
Enumerate these unions, reject those that fail \eqref{eq:rank}, and complete each with a maximum-weight forest~\cite{kruskal56}.
\end{IEEEproof}

To prove that a plan is optimal without trusting the search, we use a \emph{deletion certificate}.
If a plan uses $k$ counters, a better plan must hide a set with port rank above $r-k$.
The certificate is a small branching tree: at each node it lists a set whose two ranks differ, so every valid hidden set must drop one of these edges.
At each leaf the remaining candidates have port rank at most $r-k$.
A checker can verify this tree independently.
For the loop of \figurename~\ref{fig:intro}, the certificate is trivial.
The two-counter plan passes \eqref{eq:rank}, so $C\le2$.
And $r=3$ and $q=1$ give $C\ge r-q=2$.
On larger graphs the bound $r-q$ is not always reached, because interacting rings cannot all be hidden; then the branching tree closes the gap.

\subsection{A safe priority rule for tree plans}

A standard edge-profiling plan builds a spanning tree in some edge order and counts the edges outside it~\cite{knuth73,ball94}.
Ball and Larus then omit some of these counters with a marked heuristic~\cite[Fig.~11]{ball94}.
We use a simpler, unmarked test.
For each non-tree edge $u\to v$, omit its counter if $u^{+}$ and $v^{-}$ are already connected by tree edges in $B$.
This is the alternating fundamental-cycle test, and all such omissions are safe together.

The order matters.
Let $H$ be the \emph{critical} edges, whose tail has two or more successors and whose head has two or more predecessors.
Let $A\subseteq H$ be the edges that lie on port cycles.
\emph{Critical} priority puts $H$ first.
\emph{Cyclic} priority puts $A$ first, then $H\setminus A$, then the rest.
Inside each tier both keep the same initial order (Algorithm~\ref{alg:cycle}).

\begin{algorithm}[t]
\caption{Tree plan with cyclic priority}
\label{alg:cycle}
\small
\begin{algorithmic}[1]
\Require graph $G$, initial order $\pi$ of $E$
\State $A \gets$ non-bridge edges of $B$;\; $H\gets$ critical edges
\State $\sigma \gets$ stable sort of $\pi$ by tier: $A$, then $H\setminus A$, then rest
\State $T\gets$ Kruskal spanning tree of $G$ in order $\sigma$
\State $P\gets\emptyset$
\For{each non-tree edge $u\to v$}
  \If{$u^{+}$ and $v^{-}$ are not connected in $B(T)$}
     \State $P\gets P\cup\{u\to v\}$ \Comment{counter needed}
  \EndIf
\EndFor
\State \Return $P$ \Comment{two union--find structures, near-linear time}
\end{algorithmic}
\end{algorithm}

\begin{theorem}[Stable priority]\label{thm:priority}
Every counter omitted under critical priority is also omitted under cyclic priority.
The drop in total counters equals the drop in critical counters.
Some minimum plan also uses the fewest critical counters.
\end{theorem}

\begin{IEEEproof}[Proof sketch]
A tree edge in $A$ stays in the tree when $A$ moves forward, since it only loses competitors.
An omitted chord and its whole tree path lie on a port cycle, so they all belong to $A$.
Their path still comes before the chord, so the chord stays a chord and passes the same test.
Both orders take a maximal forest of $H$ first and leave the same number of critical chords, and every omission is critical.
\end{IEEEproof}

\tablename~\ref{tab:example} runs both rules on the loop of \figurename~\ref{fig:intro}.
Critical priority keeps three counters.
Cyclic priority puts the four edges of the port cycle into the tree first and needs only the two exits of block~3.
The two plans are not nested.
This exchange of measured edges is why the number of updates on a given trace can rise even when the number of counters falls (\S\ref{sec:eval}).

\begin{table}[t]
\centering
\caption{The two priority rules on the loop of \figurename~\ref{fig:intro}.}
\label{tab:example}
\small
\begin{tabular}{@{}lll@{}}
\toprule
Rule & Counted edges & Counters \\
\midrule
Critical first & $2\to5$,\; $3\to4$,\; $4\to5$ & 3 \\
Cyclic first & $3\to4$,\; $3\to5$ & \textbf{2} (optimal) \\
\bottomrule
\end{tabular}
\end{table}

So cyclic priority can only help.
It is not always optimal: on simple binary graphs it uses at most $5C/3$ counters, and for some tie orders a family of DAGs approaches this ratio.

\subsection{Counters versus counter updates}

Fewer counters do not always mean fewer updates.
Let $W$ be the minimum total price.

\begin{theorem}\label{thm:tradeoff}
On simple graphs with in- and out-degree at most $d\ge2$:
(i)~some price-optimal plan uses at most $dC$ counters;
(ii)~for every $\rho<d$ and every $\lambda$, some DAG has no plan with at most $\rho C$ counters and price at most $\lambda W$;
(iii)~if prices come from real walks, the complement of any maximum-weight spanning tree costs at most $(2-1/d)W$, and this factor is tight.
\end{theorem}

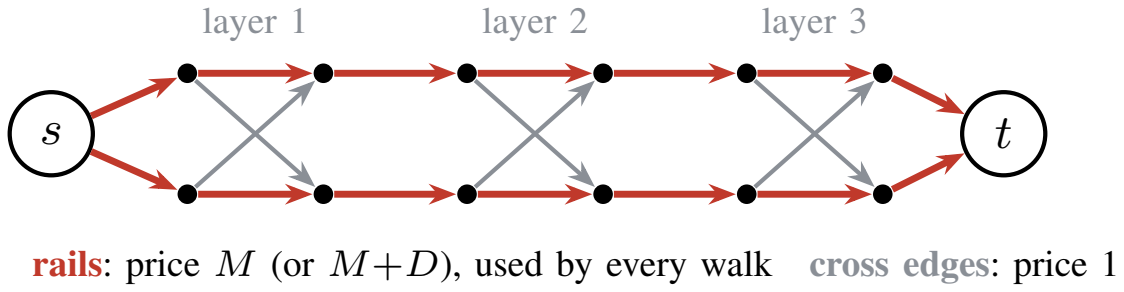
\begin{figure}[t]
\centering
\begin{tikzpicture}[x=1cm,y=1cm,
  pt/.style={circle,fill=black,inner sep=1.3pt},
  rail/.style={-{Stealth[length=1.8mm]},cyc,line width=1.3pt},
  off/.style={-{Stealth[length=1.8mm]},hid,thick}]
\node[blk,minimum size=5.5mm] (s) at (-0.9,-0.4) {$s$};
\foreach \k in {0,1,2} {
  \pgfmathsetmacro{\x}{1.85*\k}
  \node[pt] (x1\k) at (\x,0) {}; \node[pt] (x2\k) at (\x,-0.8) {};
  \node[pt] (y1\k) at (\x+0.9,0) {}; \node[pt] (y2\k) at (\x+0.9,-0.8) {};
  \draw[rail] (x1\k)--(y1\k); \draw[rail] (x2\k)--(y2\k);
  \draw[off] (x1\k)--(y2\k); \draw[off] (x2\k)--(y1\k);
  \node[font=\scriptsize,text=hid] at (\x+0.45,0.32) {layer \the\numexpr\k+1\relax};
}
\foreach \k/\n in {0/1,1/2} { \draw[rail] (y1\k)--(x1\n); \draw[rail] (y2\k)--(x2\n); }
\node[blk,minimum size=5.5mm] (t) at (5.4,-0.4) {$t$};
\draw[rail] (s)--(x10); \draw[rail] (s)--(x20);
\draw[rail] (y12)--(t); \draw[rail] (y22)--(t);
\node[font=\scriptsize,anchor=north west,align=left] at (-1.15,-1.05)
 {\textcolor{cyc}{\textbf{rails}}: price $M$ (or $M{+}D$), used by every walk\quad \textcolor{hid}{\textbf{cross edges}}: price 1};
\end{tikzpicture}
\caption{The construction behind Theorem~\ref{thm:tradeoff}(ii) for $d=2$. Hiding whole layers gives the fewest counters, but every layer that saves a counter forces a counter onto an expensive rail.}
\label{fig:rails}
\end{figure}

\begin{IEEEproof}[Proof sketch]
For (ii), stack $h$ layers (\figurename~\ref{fig:rails}), each a complete bipartite graph from $d$ inputs to $d$ outputs, joined by wires into $d$ rails from $s$ to $t$.
All layers can be hidden together, so $C$ is small.
Give the rail edges a large price $M$.
A rank count shows that each layer that saves a counter forces one more counter on a rail.
So a plan with at most $\rho C$ counters must count a number of rail edges that grows linearly with $h$, while a tree costs far less; take $M=h^2$.
For (iii), split each walk at its counted edges and charge each hidden segment to the biconnected block where it turns; keeping a heavy star in each block loses at most a $1-1/d$ share.
\end{IEEEproof}

Part (ii) holds even with perfect training data and unlimited planning time.
Recovering one block count may require counting several of its edges, even though together they carry only that block's traffic.
Part (iii) says that a profiler that cares only about updates loses less than a factor of two by using a tree.

% =================================================================
\section{Machine-Checked Proofs}
% =================================================================

The reduction has two steps that are easy to get wrong.
A rank statement becomes a statement about real profiles only after we show that every abstract difference comes from two actual batches.
A price vector becomes a real cost only after we supply executions with those counts.
We therefore checked the main results in two proof assistants (\tablename~\ref{tab:proofs}).

\begin{table}[t]
\centering
\caption{What the proof assistants check.}
\label{tab:proofs}
\small
\setlength{\tabcolsep}{3pt}
\begin{tabular}{@{}p{1.55cm}p{6.6cm}@{}}
\toprule
Tool & Checked content \\
\midrule
Coq 8.20.1 (96 files, 13 groups) & Recovery on real walks $\Leftrightarrow$ rank test; ring reduction with budget equivalences for sites and physical prices; unknown total and one-walk wrappers; first-ambiguity bound and its tight family; priority rule; deletion check \\
\addlinespace
Lean 4.37.1 (187 modules) & All labelled statements of the extended version, linked by an index; APX inequalities; one-walk DAG reduction; degree and price bounds; soundness of the certificate checker \\
\addlinespace
Kernel-evaluated & Optima of 12 compiler graphs, one per project, including the libwebp loop of \figurename~\ref{fig:intro} \\
\bottomrule
\end{tabular}
\end{table}

In Lean we proved that if the checker accepts a certificate, the plan recovers all block counts and is optimal.
We ran this checker on all 3,931 compiler graphs of \S\ref{sec:eval}.
Of these certificates, 3,884 closed at the root, and the other 47 needed at most four levels of branching.
The audit found only the standard axioms of propositional extensionality, classical choice and quotient soundness.

For twelve graphs, one per project, Lean and Coq also evaluate the full optimality proof inside the kernel (\tablename~\ref{tab:twelve}).
For each project we chose the smallest graph on which cyclic priority strictly helped and the optimum equalled $r-q$.
These are selected examples, not a sample.

\begin{table}[t]
\centering
\caption{Compiler graphs whose optima are checked inside the Coq and Lean kernels, one per project.}
\label{tab:twelve}
\small
\setlength{\tabcolsep}{4pt}
\begin{tabular}{@{}lrrrrrr@{}}
\toprule
Library & $n$ & $m$ & $q$ & Critical & Cyclic & $C$ \\
\midrule
bzip2 & 67 & 103 & 1 & 37 & 36 & 36 \\
cJSON & 15 & 21 & 1 & 7 & 6 & 6 \\
Duktape & 12 & 18 & 1 & 7 & 6 & 6 \\
FreeType & 8 & 11 & 1 & 4 & 3 & 3 \\
libpng & 14 & 19 & 1 & 6 & 5 & 5 \\
libwebp (\figurename~\ref{fig:intro}) & 6 & 8 & 1 & 3 & 2 & 2 \\
Lua & 7 & 9 & 1 & 3 & 2 & 2 \\
LZ4 & 11 & 16 & 2 & 5 & 4 & 4 \\
QuickJS & 9 & 12 & 1 & 4 & 3 & 3 \\
SQLite & 8 & 11 & 1 & 4 & 3 & 3 \\
zlib & 59 & 94 & 2 & 35 & 34 & 34 \\
Zstandard & 9 & 14 & 1 & 6 & 5 & 5 \\
\bottomrule
\end{tabular}
\end{table}

The proofs do not cover everything.
They do not verify GCC, the feasibility of branch conditions in a real program, or our Python solvers.
The complexity conclusions also rely on the known hardness of the source problems.
As an extra check, we compared the rank test with brute force on all small graphs (\tablename~\ref{tab:enum}).
For each graph we enumerated every plan and searched for two batches with equal readings and different block counts.
On the 122 trim five-vertex DAGs, 80 of the 19,632 plans first failed at two calls, as Theorem~\ref{thm:first} allows.
These checks target mistakes in conventions and code; they do not prove the general statements.

\begin{table}[t]
\centering
\caption{Brute-force comparison on all small graphs. ``Kept'' graphs are trim; ``Valid'' plans recover block counts for all known totals; ``One'' fail with one call; ``Two'' first fail at two calls.}
\label{tab:enum}
\small
\setlength{\tabcolsep}{3.5pt}
\begin{tabular}{@{}lrrrrrrr@{}}
\toprule
Class & $n$ & Kept & $q>0$ & Plans & Valid & One & Two \\
\midrule
General & 3 & 4 & 1 & 36 & 22 & 14 & -- \\
General & 4 & 144 & 94 & 11,232 & 3,224 & 8,008 & -- \\
DAG & 3 & 2 & 0 & 12 & 11 & 1 & 0 \\
DAG & 4 & 10 & 1 & 264 & 201 & 63 & 0 \\
DAG & 5 & 122 & 41 & 19,632 & 10,999 & 8,553 & \textbf{80} \\
\bottomrule
\end{tabular}
\end{table}

% =================================================================
\section{Evaluation}\label{sec:eval}
% =================================================================

The theory says the problem is hard in the worst case.
We now ask what happens on real compiled code.

\begin{itemize}
\item \textbf{RQ1:} How often does cyclic priority remove counters?
\item \textbf{RQ2:} How close does it get to the optimum?
\item \textbf{RQ3:} Do fewer counters mean fewer counter updates?
\end{itemize}

\subsection{Setup}

\begin{figure}[t]
\centering
\begin{tikzpicture}[node distance=2.8mm and 2.5mm]
\node[stp] (c) {162 C files, 12 releases\\GCC 15.2.0, \texttt{-O2}};
\node[stp,below=of c] (d) {Optimized CFG dumps\\trim, deduplicate};
\node[stp,below left=of d,xshift=6mm] (dev) {Development\\1,180 graphs\\(SQLite, zlib)\\design fixed here};
\node[stp,below right=of d,xshift=-6mm] (held) {Held-out\\2,751 graphs\\794 with $q>0$};
\node[stp,below=of held] (cmp) {Critical vs.\ cyclic\\shared random order};
\node[stp,below=of cmp] (chk) {Certificate checker\\(sound in Lean)};
\node[stp,below=7mm of dev] (exe) {Instrumented builds\\cJSON, zlib, LZ4, bzip2\\(317 functions)\\calibrate $\to$ 13 tests};
\draw[flow] (c)--(d);
\draw[flow] (d)--(dev);
\draw[flow] (d)--(held);
\draw[flow] (held)--(cmp);
\draw[flow] (cmp)--(chk);
\draw[flow,dashed] (c.west)-|([xshift=-3mm]exe.west)--(exe.west);
\end{tikzpicture}
\caption{Evaluation pipeline. Algorithms, seed, statistics and thresholds were fixed on the development graphs before the held-out graphs were placed.}
\label{fig:pipeline}
\end{figure}
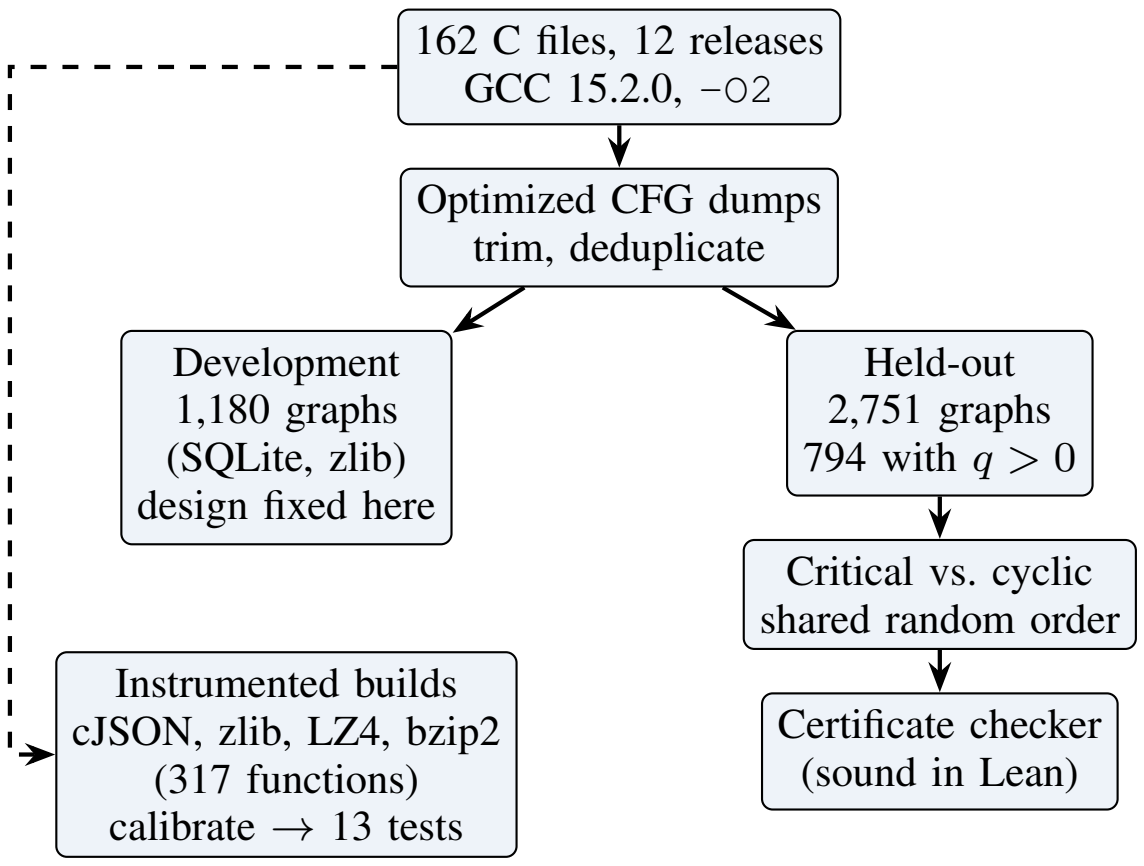

\figurename~\ref{fig:pipeline} shows the pipeline.

\textbf{Graphs.}
We compiled 162 C translation units from 12 open-source releases with GCC~15.2.0 on x86-64 Linux, using \texttt{-O2} and a fixed compiler seed.
We read the optimized control-flow graphs, dropped 76 of 6,885 functions with no path to the exit, and removed 2,878 duplicate graphs.
SQLite and zlib gave 1,180 development graphs.
The other ten releases gave 2,751 held-out graphs.
Only the 794 graphs with at least one port cycle ($q>0$) can differ between the two orders.
The rest tie by necessity.

\textbf{Design.}
For each eligible graph we drew one uniform random edge order and used it for both rules.
Our primary test was fixed before the held-out run: is the probability $p$ that cyclic priority saves a counter above 0.10?
We planned for 0.20 and rejected at 101 or more wins out of 794.
The graphs may have different $p_i$, so we used a tail bound that holds for any mix.
For $S$ wins among $a$ independent orders with mean probability $p$, concavity gives $\mathbb{E}\,e^{uS}\le(1-p+pe^{u})^{a}$, and the Chernoff--Hoeffding bound~\cite{hoeffding63} gives the threshold.
This test has size at most 0.04819 and power above 0.99999 at 0.20.
On the development graphs the rule had won 94 of 350 times.
An internal commit fixed the inputs, seed, algorithms and thresholds before placement, and a separate implementation recomputed the decision.
There was no public preregistration.
We also ran a placebo that promotes a random critical subset of the same size.

\textbf{Builds.}
We inserted counters after GCC's optimized GIMPLE pass in cJSON, zlib, LZ4 and bzip2, and compared every recovered block vector with a build that counts every block directly.
One function failed a boundary check, leaving 317 of 318.
One workload set calibrated the plans, and 13 upstream tests, fixed in advance, evaluated them.

\subsection{RQ1: How often does cyclic priority help?}

\begin{figure}[t]
\centering
\includegraphics[width=\columnwidth]{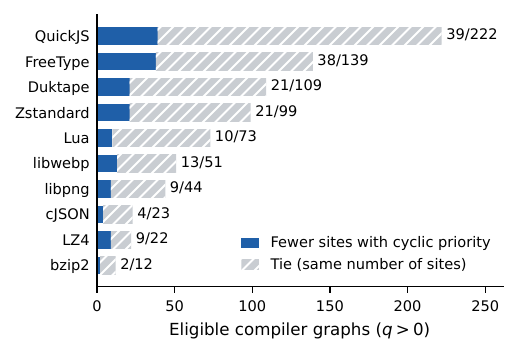}
\caption{Cyclic priority removed counters on some graphs in every project. Each bar is one project's eligible graphs; labels give wins over eligible graphs (166 of 794 overall).}
\label{fig:perproject}
\end{figure}

Cyclic priority saved counters on 166 of the 794 eligible graphs (20.91\%; conservative 95\% interval $[0.1717,0.2500]$).
This passes the threshold of 101, so we reject $p\le0.10$.
It never lost a counter.
\figurename~\ref{fig:perproject} shows that every project had wins.
The placebo, in contrast, improved 40 graphs, worsened 50 and added 33 counters in total.

After the experiment we also bounded $p$ exactly for this panel, without sampling, by working on biconnected blocks.
The result lies between 20.01\% and 20.65\%.
\tablename~\ref{tab:orders} shows that the gain does not depend on one lucky order.

\begin{table}[t]
\centering
\caption{Graphs where cyclic priority saved counters, under other edge orders (out of 794).}
\label{tab:orders}
\small
\begin{tabular}{@{}lr@{}}
\toprule
Initial order & Graphs improved \\
\midrule
Primary random order & \textbf{166} \\
32 further random seeds & 151--180 \\
Order emitted by GCC & 168 \\
Reversed GCC order & 127 \\
Ordered by edge head & 96 \\
\bottomrule
\end{tabular}
\end{table}

\subsection{RQ2: How close to the optimum?}

\tablename~\ref{tab:sites} compares all plans on the held-out panel.
A plain tree plan is 1,738 counters above the optimum.
The original marked heuristic of Ball and Larus closes about a third of this gap.
Cyclic priority closes almost all of it: it ends 14 counters above the optimum, on 11 graphs.
Its 249 saved counters are all critical counters, which fell from 4,618 to 4,369.

\begin{table}[t]
\centering
\caption{Counters over the held-out panel (2,751 graphs). ``All'' adds 21,725 counters on graphs with $q=0$. ``Excess'' is the distance to the certified optimum.}
\label{tab:sites}
\small
\setlength{\tabcolsep}{4pt}
\begin{tabular}{@{}lrrr@{}}
\toprule
Plan & $q>0$ & All & Excess \\
\midrule
Tree complement & 36,285 & 58,010 & 1,738 \\
Marked, original order~\cite{ball94} & 35,725 & 57,450 & 1,178 \\
Unmarked, original order & 35,591 & 57,316 & 1,044 \\
Marked, critical first & 35,150 & 56,875 & 603 \\
Unmarked, critical first & 34,810 & 56,535 & 263 \\
Same-size placebo & 34,843 & 56,568 & 296 \\
\textbf{Unmarked, cyclic first} & \textbf{34,561} & \textbf{56,286} & \textbf{14} \\
Minimum (certified) & 34,547 & 56,272 & 0 \\
\bottomrule
\end{tabular}
\end{table}

Most of the theoretical room is never usable.
The held-out graphs have $q$ summing to 2,082, but only 1,738 counters can actually be saved.
Ordinary self-loops, which can never be hidden, account for most of this difference (the sum drops to 1,778 without them).
Interactions between port cycles, the source of hardness, cost the remaining 40.
The placement run itself took 0.98 seconds on one CPU.

\textbf{The compiler stage matters.}
Just before GCC's final optimization pass, none of 2,781 held-out graphs had a port cycle.
In 737 of the 794 eligible pairs, the earlier graph was a subdivision of the later one.
A one-in, one-out block on a port cycle breaks that cycle.
So the chance to save counters can appear or vanish with no change in branch structure.

\textbf{Block counters are a different interface.}
If a probe can count a block directly, the classical node-flow method applies~\cite{knuth73,nahapetian73}.
It used 55,928 counters against 56,272 for the best edge plan, a difference on 225 graphs.
All 420 simple binary graphs tied.

\textbf{Fewest counters and lowest price differ on real graphs.}
As a proxy for update cost we used GCC's own edge-frequency estimates, adding one and doubling critical edges (\tablename~\ref{tab:gccprice}).
These scores need not conserve flow, so they only describe the graphs.
The cheapest plan with the fewest counters cost more than a plain tree.
And the cheapest plan overall needed 659 more counters than the minimum.
On 260 graphs no plan reached both minima, as Theorem~\ref{thm:tradeoff} allows.

\begin{table}[t]
\centering
\caption{Estimated update cost from GCC's edge-frequency estimates over the held-out graphs.}
\label{tab:gccprice}
\small
\setlength{\tabcolsep}{4pt}
\begin{tabular}{@{}lrr@{}}
\toprule
Plan & Estimated cost & Counters \\
\midrule
Max.-weight tree complement & 53,920,729 & -- \\
\quad + all safe omissions & 53,767,703 & -- \\
\quad + cyclic priority within ties & 53,761,943 & -- \\
Minimum price, then fewest counters & \textbf{53,733,349} & 56,931 \\
Fewest counters, then cheapest & 54,074,162 & \textbf{56,272} \\
\bottomrule
\end{tabular}
\end{table}

\subsection{RQ3: Do fewer counters mean fewer updates?}

On the calibration workloads, the two static rules used 6,246 and 6,198 counters.
Removing 48 counters saved only 3,100 of about 138 million updates.

\begin{figure}[t]
\centering
\includegraphics[width=0.92\columnwidth]{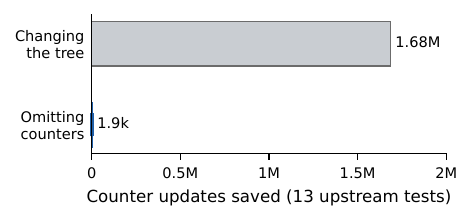}
\caption{Where the apparent saving of 1,685,341 updates came from. Almost all of it came from choosing a different spanning tree among trees that tie on calibration cost.}
\label{fig:attribution}
\end{figure}

The transfer tests give a clearer picture (\tablename~\ref{tab:updates}).
The best block plan, chosen on calibration counts, appeared to save 1,685,341 updates over the calibrated tree plan.
But two things changed at once: the tree, and the counters omitted from it.
To separate them, we built the maximum-weight tree inside the block plan's hidden edges, using the same calibration prices.
This tree is equally good on calibration, and its counters contain the block plan's counters.
\figurename~\ref{fig:attribution} shows the split.
Changing the tree saved 1,683,473 updates.
Omitting counters saved 1,868.

\begin{table}[t]
\centering
\caption{Counter updates over the 13 upstream tests (excluding 475,446 entry updates common to all rows). $\dagger$: rule added after seeing these results.}
\label{tab:updates}
\small
\setlength{\tabcolsep}{4pt}
\begin{tabular}{@{}lrr@{}}
\toprule
Plan & Counters & Updates \\
\midrule
Static, critical first & 6,246 & 43,353,185 \\
Static, cyclic first & 6,198 & 43,253,455 \\
Static minimum counters & 6,198 & 32,211,187 \\
Block counters & 6,147 & 33,585,155 \\
Block plan translated to edges & 7,157 & 32,983,542 \\
\midrule
Calibrated tree & 6,418 & 26,557,450 \\
Calibrated, marked rule & 6,284 & 26,482,493 \\
Calibrated, cyclic priority & 6,226 & 26,382,811 \\
Counters first, updates second & 6,198 & 24,872,280 \\
\textbf{Updates first, counters second} & 6,226 & \textbf{24,872,109} \\
\midrule
Matched tree $\dagger$ & 6,418 & 24,873,977 \\
Identifier-order tree $\dagger$ & 6,418 & 24,827,346 \\
Identifier tree with omissions $\dagger$ & 6,415 & 24,827,346 \\
\bottomrule
\end{tabular}
\end{table}

This split depends on which equally good tree we match.
We therefore computed the full range over all compatible trees (they exist for all 317 functions).
Every such tree achieves at least 1,447,513 of the 1,685,341 saving.
And a post hoc tree that simply breaks ties by edge identifier beat the best block plan by 44,763 updates.
A single tie can decide the comparison: in one bzip2 function, two edges with zero calibration cost ran 431,368 times and once in the tests.

\tablename~\ref{tab:buildchecks} lists how we checked the builds.
All 46,675 block vectors reconstructed from 25 sparse plans matched the direct builds.
Only 13,375 of them involved a called function, and repeating an exercise with new probes checks the decoder without creating new workloads.

\begin{table}[t]
\centering
\caption{Checks on the instrumented builds.}
\label{tab:buildchecks}
\small
\setlength{\tabcolsep}{4pt}
\begin{tabular}{@{}lr@{}}
\toprule
Item & Count \\
\midrule
Functions kept (of 318) & 317 \\
Calibration block visits observed & 286,468,998 \\
Generated function--workload pairs checked & 951 \\
Upstream function--workload pairs checked & 916 \\
Sparse plans built & 25 \\
Block vectors equal to direct counts & 46,675 of 46,675 \\
\bottomrule
\end{tabular}
\end{table}
We did not measure running time, code size or cache effects.

% =================================================================
\section{Discussion}
% =================================================================

\textbf{What the theory changes.}
For three decades, profiler designers could not tell whether the gap between tree plans and the true minimum was a missing trick or a real barrier.
It is a real barrier.
It comes from rings that meet at shared blocks, and it is already present in simple acyclic graphs with binary branches and joins.
Unless P = NP, a profiler that wants a guaranteed minimum must either pay exponential time in some parameter or accept a heuristic.

\textbf{Why hardness rarely bites in practice.}
Compiled functions have few port cycles, and these cycles rarely interact.
On our panel, interactions cost only 40 counters in total.
This is why cyclic priority comes within 14 counters of the optimum, and why we could certify the exact optimum on every graph.
The hardness is real, but its source is rare in these graphs.

\textbf{What a smaller plan does not buy.}
Fewer counters and fewer updates are different goals (Theorem~\ref{thm:tradeoff}).
Our builds show the gap clearly: the measured update saving came almost entirely from which tree was chosen among equally good ones.
A study that credits update savings to a block-only plan should first match the tree.
Without that control, we would have drawn the opposite conclusion.

\textbf{Practical advice.}
First decide whether the consumer needs edge counts, block counts or only coverage bits.
If block counts suffice and probes sit on edges, compute $q$.
If $q=0$, a tree is already optimal.
If $q>0$, use cyclic priority, which needs only a bridge search and two union--find structures, and use a deletion certificate to bound the remaining gap.
If updates matter most, evaluate on separate inputs and match tree ties before crediting any saving.

\textbf{Threats to validity.}
Our graphs are a convenience sample of selected translation units; deduplication still leaves related graphs.
The structural optimum allows every walk, so it may exceed what branch conditions permit.
The builds cover four C libraries, single-threaded terminating runs and a limited set of inputs.
Counter overflow, exceptional exits and thread interference can break the model, and instrumentation can perturb the program it observes~\cite{xu19}.
The order comparison concerns a fixed panel of graphs, and the transfer comparison concerns particular executions; reproducing one does not establish the other.

% =================================================================
\section{Related Work}
% =================================================================

\textbf{Path and coverage profiling.}
Path profiling~\cite{ball96,afraz15} and node-centric path tracing~\cite{huang26} record order or finer path distinctions; a multiset of block counts cannot answer those questions.
Coverage instrumentation~\cite{agrawal94,tikir02,ohmann16,michini24,chen22} records bits.
Coverage-guided fuzzers may separate paths or contexts~\cite{nagy19,priamo26}.
A smaller exact block profile cannot preserve those distinctions, nor by itself make tests more effective~\cite{barani23}.

\textbf{Lowering profiling cost by other means.}
Reusing affine variables~\cite{frenot24} replaces some counters with program state.
Symbolic block counts exploit structured kernels~\cite{qiu26}.
Profile inference and stale-profile matching accept prediction error~\cite{he22,ayupov24}; our recovery guarantee fixes one graph and permits none.
Optimizer-aware instrumentation changes where updates occur~\cite{basso23,ling26}.
Sampling with context~\cite{he24} and partially context-sensitive profiles~\cite{vukasovic23} change what information is collected.
These methods are complementary to ours: they change the evidence, while we fix the graph and ask for exact counts with the fewest counters.

\textbf{Reusing profiles across inputs.}
Profiles can be reused on workloads other than the one that produced them~\cite{ugur22,pal26}.
Our transfer study raises a related question: with the same calibration counts, would another plan have transferred better?
We held calibration fixed and found that ties between equally good trees decided most of the answer.

\textbf{Graph algorithms.}
Reconnecting opposite ports by protected edges links our problem to subset feedback set problems~\cite{even00,xiao12} and to covering vectors by spaces~\cite{fomin18}.
General hardness there does not imply our result, because our instances are bipartite, carry physical prices, and must arise from real control flow.
Approximating feedback vertex set~\cite{bafna99} also differs from approximating the counter budget, because of the additive term in Theorem~\ref{thm:exact}.

% =================================================================
\section{Conclusion}
% =================================================================

Ball and Larus asked in 1994 how to recover every block count with the fewest edge counters, and conjectured that the problem is NP-complete.
We proved their conjecture in all three observation settings, on simple acyclic graphs with binary branches and joins, and checked the main results in Coq and Lean.
The difficulty comes from port cycles that interact through shared blocks.
On real compiled code these interactions are rare, so a simple priority rule comes very close to the optimum.
But fewer counters did not mean fewer updates: in our builds, the choice among equally good trees mattered far more.
An open question remains: can a profiler predict, before choosing a tree, which tie will matter on future inputs?

\section*{Data Availability}
Selected results have been formally verified in Lean~4.
We plan to release the formalization and verification scripts after peer review.

% =================================================================


\begin{thebibliography}{99}\small

\bibitem{knuth73}
D.~E. Knuth and F.~R. Stevenson, ``Optimal measurement points for program frequency counts,'' \emph{BIT}, vol.~13, no.~3, pp.~313--322, 1973.

\bibitem{nahapetian73}
A.~Nahapetian, ``Node flows in graphs with conservative flow,'' \emph{Acta Informatica}, vol.~3, no.~1, pp.~37--41, 1973.

\bibitem{probert82}
R.~L. Probert, ``Optimal insertion of software probes in well-delimited programs,'' \emph{IEEE Trans. Softw. Eng.}, vol.~SE-8, no.~1, pp.~34--42, 1982.

\bibitem{ball92}
T.~Ball and J.~R. Larus, ``Optimally profiling and tracing programs,'' in \emph{Proc. 19th ACM SIGPLAN-SIGACT Symp. Principles of Programming Languages (POPL)}, 1992, pp.~59--70.

\bibitem{ball94}
T.~Ball and J.~R. Larus, ``Optimally profiling and tracing programs,'' \emph{ACM Trans. Program. Lang. Syst.}, vol.~16, no.~4, pp.~1319--1360, 1994.

\bibitem{ball96}
T.~Ball and J.~R. Larus, ``Efficient path profiling,'' in \emph{Proc. 29th IEEE/ACM Int. Symp. Microarchitecture (MICRO)}, 1996, pp.~46--57.

\bibitem{chen22}
L.~Chen, E.~Hoag, K.~Lee, J.~Mestre, and S.~Pupyrev, ``Minimum coverage instrumentation,'' arXiv:2208.13907, 2022.

\bibitem{agrawal94}
H.~Agrawal, ``Dominators, super blocks, and program coverage,'' in \emph{Proc. 21st ACM POPL}, 1994, pp.~25--34.

\bibitem{tikir02}
M.~M. Tikir and J.~K. Hollingsworth, ``Efficient instrumentation for code coverage testing,'' in \emph{Proc. ACM ISSTA}, 2002, pp.~86--96.

\bibitem{ohmann16}
P.~Ohmann, D.~B. Brown, N.~Neelakandan, J.~Linderoth, and B.~Liblit, ``Optimizing customized program coverage,'' in \emph{Proc. 31st IEEE/ACM ASE}, 2016, pp.~27--38.

\bibitem{michini24}
C.~Michini, P.~Ohmann, B.~Liblit, and J.~Linderoth, ``A set-covering approach to customized coverage instrumentation,'' \emph{INFORMS J. Comput.}, vol.~36, no.~1, pp.~21--38, 2024.

\bibitem{alimonti00}
P.~Alimonti and V.~Kann, ``Some APX-completeness results for cubic graphs,'' \emph{Theor. Comput. Sci.}, vol.~237, no.~1--2, pp.~123--134, 2000.

\bibitem{dietzfelbinger15}
M.~Dietzfelbinger and R.~Jaberi, ``On testing single connectedness in directed graphs and some related problems,'' \emph{Inf. Process. Lett.}, vol.~115, no.~9, pp.~684--688, 2015.

\bibitem{kruskal56}
J.~B. Kruskal, ``On the shortest spanning subtree of a graph and the traveling salesman problem,'' \emph{Proc. Amer. Math. Soc.}, vol.~7, no.~1, pp.~48--50, 1956.

\bibitem{afraz15}
M.~Afraz, D.~Saha, and A.~Kanade, ``P3: Partitioned path profiling,'' in \emph{Proc. ESEC/FSE}, 2015, pp.~485--495.

\bibitem{huang26}
H.~Huang and Z.~Su, ``Revisiting path coverage tracing from a node-centric view,'' \emph{Proc. ACM Program. Lang.}, vol.~10, no.~OOPSLA2, pp.~487--514, 2026.

\bibitem{nagy19}
S.~Nagy and M.~Hicks, ``Full-speed fuzzing: Reducing fuzzing overhead through coverage-guided tracing,'' in \emph{Proc. IEEE S\&P}, 2019, pp.~787--802.

\bibitem{priamo26}
G.~Priamo, D.~C. D'Elia, M.~Payer, and L.~Querzoni, ``Towards path-aware coverage-guided fuzzing,'' in \emph{Proc. IEEE/ACM CGO}, 2026, pp.~84--97.

\bibitem{barani23}
M.~Barani, Y.~Labiche, and A.~Rollet, ``On factors that impact the relationship between code coverage and test suite effectiveness: A survey,'' in \emph{Proc. IEEE ICSTW}, 2023, pp.~381--388.

\bibitem{frenot24}
L.~Frenot and F.~M.~Q. Pereira, ``Reducing the overhead of exact profiling by reusing affine variables,'' in \emph{Proc. 33rd ACM SIGPLAN CC}, 2024, pp.~150--161.

\bibitem{qiu26}
J.~Qiu, R.~Dong, and S.~Pai, ``Symbolic basic block profiling for machine learning kernels,'' \emph{Proc. ACM Program. Lang.}, vol.~10, no.~OOPSLA2, pp.~1018--1045, 2026.

\bibitem{he22}
W.~He, J.~Mestre, S.~Pupyrev, L.~Wang, and H.~Yu, ``Profile inference revisited,'' \emph{Proc. ACM Program. Lang.}, vol.~6, no.~POPL, pp.~1--24, 2022.

\bibitem{ayupov24}
A.~Ayupov, M.~Panchenko, and S.~Pupyrev, ``Stale profile matching,'' in \emph{Proc. 33rd ACM SIGPLAN CC}, 2024, pp.~162--173.

\bibitem{basso23}
M.~Basso, A.~Prokopec, A.~Ros\`a, and W.~Binder, ``Optimization-aware compiler-level event profiling,'' \emph{ACM Trans. Program. Lang. Syst.}, vol.~45, no.~2, pp.~1--50, 2023.

\bibitem{ling26}
H.~Ling, Y.~Guo, and C.~Zhang, ``Optimizer-friendly instrumentation for event quantification with PRUE algorithm,'' in \emph{Proc. ACM ASPLOS}, 2026, pp.~1333--1348.

\bibitem{even00}
G.~Even, J.~Naor, B.~Schieber, and L.~Zosin, ``Approximating minimum subset feedback sets in undirected graphs with applications,'' \emph{SIAM J. Discrete Math.}, vol.~13, no.~2, pp.~255--267, 2000.

\bibitem{xiao12}
M.~Xiao and H.~Nagamochi, ``An FPT algorithm for edge subset feedback edge set,'' \emph{Inf. Process. Lett.}, vol.~112, no.~1--2, pp.~5--9, 2012.

\bibitem{fomin18}
F.~V. Fomin, P.~A. Golovach, D.~Lokshtanov, and S.~Saurabh, ``Covering vectors by spaces: Regular matroids,'' \emph{SIAM J. Discrete Math.}, vol.~32, no.~4, pp.~2512--2565, 2018.

\bibitem{bafna99}
V.~Bafna, P.~Berman, and T.~Fujito, ``A 2-approximation algorithm for the undirected feedback vertex set problem,'' \emph{SIAM J. Discrete Math.}, vol.~12, no.~3, pp.~289--297, 1999.

\bibitem{bangjensen17}
J.~Bang-Jensen, S.~Bessy, B.~Jackson, and M.~Kriesell, ``Antistrong digraphs,'' \emph{J. Combin. Theory, Ser. B}, vol.~122, pp.~68--90, 2017.

\bibitem{hoeffding63}
W.~Hoeffding, ``Probability inequalities for sums of bounded random variables,'' \emph{J. Amer. Statist. Assoc.}, vol.~58, no.~301, pp.~13--30, 1963.

\bibitem{elbaum05}
S.~Elbaum and M.~Diep, ``Profiling deployed software: Assessing strategies and testing opportunities,'' \emph{IEEE Trans. Softw. Eng.}, vol.~31, no.~4, pp.~312--327, 2005.

\bibitem{he24}
W.~He, H.~Yu, L.~Wang, and T.~Oh, ``Revamping sampling-based PGO with context-sensitivity and pseudo-instrumentation,'' in \emph{Proc. IEEE/ACM CGO}, 2024, pp.~322--333.

\bibitem{vukasovic23}
M.~Vukasovic and A.~Prokopec, ``Exploiting partially context-sensitive profiles to improve performance of hot code,'' \emph{ACM Trans. Program. Lang. Syst.}, vol.~45, no.~4, pp.~1--64, 2023.

\bibitem{ugur22}
M.~Ugur, C.~Jiang, A.~Erf, T.~A. Khan, and B.~Kasikci, ``One profile fits all: Profile-guided Linux kernel optimizations for data center applications,'' \emph{ACM SIGOPS Oper. Syst. Rev.}, vol.~56, no.~1, pp.~26--33, 2022.

\bibitem{pal26}
S.~Pal and P.~A. Kulkarni, ``Empirical observations about profile-guided optimizations for mainstream C/C++ compilers,'' in \emph{Proc. ACM SIGPLAN/SIGBED LCTES}, 2026, pp.~28--42.

\bibitem{xu19}
H.~Xu, Q.~Wang, S.~Song, L.~K. John, and X.~Liu, ``Can we trust profiling results? Understanding and fixing the inaccuracy in modern profilers,'' in \emph{Proc. ACM ICS}, 2019, pp.~284--295.

\end{thebibliography}
\end{document}